\documentclass[11pt,a4paper]{article}
\usepackage[margin=25mm,headheight=14pt]{geometry}
\usepackage[T1]{fontenc}
\usepackage[utf8]{inputenc}
\usepackage{lmodern,microtype}
\usepackage{amsmath,amssymb,amsthm}
\usepackage{booktabs,tabularx,longtable,array}
\usepackage{enumitem,xcolor,graphicx,fancyhdr,url}
\usepackage[hidelinks,pdfauthor={Maksym Nechepurenko},pdftitle={Settlement Observability under CFTC Section 16.03: Part I: What the Disclosure Record Can Identify},pdfsubject={Event-contract disclosure and settlement observability},pdfkeywords={prediction markets, event contracts, settlement, public disclosure, temporal constraints, partial identification}]{hyperref}
\usepackage{bookmark,xurl}
\usepackage{needspace}
\setlist[itemize]{leftmargin=1.5em,itemsep=2pt,topsep=3pt}
\setlist[enumerate]{leftmargin=1.7em,itemsep=3pt,topsep=3pt}
\newtheorem{proposition}{Proposition}
\newtheorem{definition}{Definition}
\newtheorem{lemma}{Lemma}
\newcommand{\RR}{\mathbb{R}}
\newcommand{\HH}{\mathcal{H}}
\newcommand{\II}{\mathcal{I}}
\newcommand{\GG}{\mathcal{G}}

\newcolumntype{Y}{>{\raggedright\arraybackslash}X}
\newcolumntype{P}[1]{>{\raggedright\arraybackslash}p{#1}}
\title{\vspace{-12mm}\textbf{Settlement Observability under CFTC \S\,16.03}\\[4pt]
\large Part I: What the Disclosure Record Can Identify}
\author{Maksym Nechepurenko\\
\small Research Department of Devnull FZCO, Dubai, UAE\\
\small \href{mailto:maksym@devnull.ae}{maksym@devnull.ae}\\
\small ORCID: \href{https://orcid.org/0000-0002-9515-8841}{0000-0002-9515-8841}}
\date{1 December 2026\thanks{Source cut-off: 30 November 2026.}}

\begin{document}
\maketitle
\vspace{-6mm}
\begin{abstract}
The Commodity Futures Trading Commission (CFTC) has adopted new reporting requirements for certain event contracts. We audit \S\,16.03 against three duration targets: source publication to exchange determination, its collector-relative counterpart, and determination to a venue settlement state. The settlement items added by \S\,16.03(b)(2) name the event's time and date, conditional on occurrence, and a determining source. They do not themselves supply the source-publication, determination, or settlement-state timestamps needed for these targets. The mandate therefore does not guarantee direct evaluation. Identification depends on additional records and their semantic binding. We bind endpoints to predicates, retain precision and observation assumptions, and compute compatible duration ranges using classical difference constraints. Outputs distinguish points, finite intervals, one-sided bounds, unbounded ranges, and targets that cannot yet be evaluated. Observationally equivalent histories show why public records need not identify account cash availability without an additional link. Constructed examples address stale negative observations, shared clock error, reduced timestamp precision, and inconsistent evidence. Exact-arithmetic calculations are checked by exhaustive assignment enumeration within 120 sampled closed systems and 2{,}300 sampled strict systems. No venue latency is estimated. A proposed, unregistered protocol specifies a small Consumer Price Index (CPI) contract case series after 29 January 2027. The contribution is an auditable application of established identification and temporal-reasoning methods to the disclosure regime, with a prospective test of its practical information content.
\end{abstract}

\section{Introduction}

When a market is described as settled, an observer may mean that the event has occurred, that decisive evidence is public, that the exchange has determined an outcome, that an account has been credited, or that the proceeds can finance another position. A timestamp attached to one of these objects does not identify the others merely because a dataset labels the column \emph{settlement}.

The Commodity Futures Trading Commission (CFTC) announced its final rule on 23 November 2026 \cite{cftc-release}; \emph{Data Reporting Requirements for Certain Event Contracts} was published in the Federal Register on 30 November 2026. The rule takes effect on 29 January 2027; the settlement and transaction-publication provisions central to this study share that compliance date \cite[pp.~77290, 77316--17]{cftc-rule}. This creates an opportunity to state a measurement design before observing implementation.

\Needspace{7\baselineskip}
The question is narrower than whether public transparency is desirable:
\begin{quote}
Which publication-to-determination and determination-to-settlement-state intervals can an independent observer recover from the public disclosures prescribed by \S\,16.03, and what additional evidence is needed to identify or finitely bound them?
\end{quote}

Part of the answer is documentary and available now. The settlement information that \S\,16.03(b)(2) adds to the public record comprises whether the event occurred and, if so, the event and the time and date it occurred, together with the source used to determine whether the event occurred. No source-publication time, determination time, or settlement-state time is among those items, and the Commission declined a request to add separate clocks \cite[p.~77300]{cftc-rule}. The three duration contrasts fixed in Section~\ref{sec:protocol} are formed from exactly such records. The mandate alone therefore does not guarantee that they can be evaluated directly. This is not a finding that the targets are unbounded: other applicable public fields, structural constraints, and additional venue or source records may bound them. The remaining question is empirical: which additional evidence is actually published, captured, semantically bound, and usable after implementation?

Account credit and action-specific availability are separate targets: we ask when public observations leave them unidentified and what additional account evidence would be needed. This is not a new distinction between resolution and settlement. Prior work has already developed functional comparison certificates, public state-path measurement, first and stable contractual decidability, and finality evidence requirements \cite{nechepurenko-twomodels,nechepurenko-kalshi,nechepurenko-decidability,nechepurenko-ris2}. Related work addresses source vintages and terminal-price staleness \cite{nechepurenko-vintages,nechepurenko-staleness}. The computational machinery is the classical simple temporal problem \cite{dechter1991}, not a new shortest-path theorem.

The contribution is the application to the new disclosure regime, in three parts. First, a field-to-target audit maps the reporting architecture to specific observation claims, separates the mandated record from additional access, and states the documentary limitation above. Second, an explicit procedure translates heterogeneous observations into explicit temporal constraints and preserves semantic uncertainty, shared-clock information, strict inequalities, and missing endpoints. Third, a fixed, modest post-implementation audit is specified so that failure to reconstruct a timeline is reported as a result rather than silently discarded. Endpoint distinctions, graded observation of finality coordinates, snapshot bracketing, interval contrasts, and two-history arguments are inherited from the earlier work credited in Appendix~\ref{sec:intro-overlap}.

Part I is complete as a documentary and methodological study. Its numerical examples are constructed. Part II is prospective: the actual implementation, collection coverage, and empirical endpoint ranges are unknown at the cut-off.

\section{What is disclosed, and to whom?}
\label{sec:regulatory}

\subsection{The reporting architecture}

Coverage is conditional: \S\,16.03(a) combines specified statutory swap status, listing on a designated contract market (DCM) and clearing through a derivatives clearing organization (DCO), full collateralization, and the prescribed binary or variable payout structure. Event linkage alone is insufficient. Paragraph (b)(2) applies \S\,16.01 and adds information related to the settlement of the contract, to be recorded, reported under \S\,16.01(d) and published under \S\,16.01(e). The added items are: whether the event occurred; if so, the event and its time and date; and the source used to determine whether it occurred. Paragraph (f) requires public dissemination of the execution timestamp, ticker, quantity, and price in United States dollars as soon as technologically practicable, with at least one year's free availability. Paragraphs (b)(3) and (g) concern Commission reporting or retained identifying information, rather than that tape \cite[\S\,16.03, p.~77337]{cftc-rule}.

The occurrence condition plainly governs the event and its time. The source element closes the same sentence and is described as the source used to determine \emph{whether} the event occurred, a description that is meaningful for either outcome. We do not read the condition as necessarily reaching it; Section~\ref{sec:layers} records how the submission schema treats that element.

For the public settlement channel, the incorporated \S\,16.01(e) uses a next-business-day publication framework, and the preamble treats the added settlement information as a component of the settlement price reported under \S\,16.01(b)(2)(ii) \cite[pp.~77299--300]{cftc-rule}. The submission timetable under \S\,16.01(d) is a different obligation \cite[\S\,16.01(d)--(e)]{cfr1601}. A researcher must therefore preserve both the record's asserted event time and when the record was actually available to the researcher.

The express one-year free-availability requirement in \S\,16.03(f) concerns transaction data. It does not, by itself, establish an identical retention requirement for every settlement notice, source version, or lifecycle object. Our archive plan preserves those objects for measurement; it does not infer their retention from the transaction-tape provision. Regulatory public disclosure, Commission submission, and research archiving are three different things throughout this paper.

\begin{table}[htbp]
\centering\small
\caption{Access classes used by this paper. These are analytical categories, not statutory labels.}
\label{tab:access}
\begin{tabularx}{\textwidth}{P{16mm}YY}
\toprule
Class & Evidence set & Appropriate claim boundary\\
\midrule
\(O_0\) & The complete public information prescribed by the applicable provisions: the added settlement items, the execution tape, and the other applicable market-data fields. & A minimum disclosure obligation does not establish what every venue voluntarily exposes.\\
\(O_1\) & Actually captured public information: venue interfaces, extra lifecycle fields, source versions, and collection logs. & Extra fields may improve identification, conditional on meanings, precision, and capture coverage.\\
\(O_2\) & Consented account records, reconciliation evidence, and justified availability observations. & Evidence describes a specified account and proceeds; it does not automatically generalize to all holders.\\
\bottomrule
\end{tabularx}
\end{table}

These classes classify content and access; they are not automatically nested observed datasets. \(O_0\) is a normative information specification, whereas a collector's \(O_1\) may miss required disclosures. The analysis must use evidence actually retained. A public-information feed may require authentication. The primary analysis is designed to remain useful without \(O_2\).

\subsection{Three documentary layers for the outcome time element}
\label{sec:layers}

Three official texts bear on the time element of the added settlement information. They are not the same kind of text, and they do not say the same thing (Table~\ref{tab:layers}).

\begin{table}[htbp]
\centering\small
\caption{Documentary layers for the outcome time element. Page references are to the final rule \cite{cftc-rule} and the Guidebook \cite{cftc-guide}.}
\label{tab:layers}
\begin{tabularx}{\textwidth}{P{31mm}YY}
\toprule
Layer & What it says & Interpretation boundary\\
\midrule
Operative rule text, \S\,16.03(b)(2), p.~77337 & Whether the event occurred; if so, the event and the time and date it occurred; the source used to determine whether it occurred. & Does not specify source-publication, determination, or settlement-state timestamp records.\\
\addlinespace
Preamble, sections II.B.2--3, p.~77300; note~266, p.~77308 & Treats the revised record--report--publish wording as also addressing a request for public dissemination of a settlement timestamp and settlement source. Declines separate event, source-publication, and DCM-resolution timestamps and other additional elements at this time. Notes that DCMs may publish more. & Explanatory text. Its terminology does not create an operative equality among event, determination, and settlement times.\\
\addlinespace
Guidebook submission schema, pp.~11, 17--18 & Outcome codes include nonoccurrence and ``other''. \texttt{Outcome\_timestamp}, defined as the date and time of the event, and \texttt{Outcome\_settlement\_source} are marked M, which the Guidebook defines as strictly required. Reduced precision is permitted (note~7). & Describes Commission submissions, not a public export. Specifies no substitute clock for a nonoccurrence row.\\
\bottomrule
\end{tabularx}
\end{table}

Read together, the layers leave a concrete interpretive and implementation question, sharpest for nonoccurrence. The operative sentence conditions the event time on occurrence. The submission schema marks its event-time row as strictly required and does not say what a nonoccurrence row should carry. We describe this as a difference in conditionality. It is not a legal contradiction, and it does not show that a submitted or published event time may denote occurrence, determination, or settlement interchangeably. Three things are kept apart throughout: a source's literal description of a field, any convention later observed in published records, and the analyst's interpretation. The diagnostic in Section~\ref{sec:f0} addresses the second.

\subsection{The documentary result}
\label{sec:result}

Among the settlement items added by paragraph (b)(2), the only time element is the time and date the event occurred. \(O_0\) as a whole is larger: it also contains the execution timestamps of paragraph (f) and the daily market data of \S\,16.01. None of these is a source-publication, determination, or settlement-state timestamp record. The three duration contrasts fixed in Section~\ref{sec:protocol} are formed from such records (Table~\ref{tab:ceiling}). \emph{The mandate alone therefore does not guarantee that those contrasts can be evaluated directly.}

For the additional venue records in Table~\ref{tab:ceiling}, REST denotes representational state transfer, the interface architecture used to retrieve those records.

\begin{table}[htbp]
\centering\small
\caption{From the mandate to the fixed targets. Reported-value contrasts and physical-transition contrasts are separate rows.}
\label{tab:ceiling}
\begin{tabularx}{\textwidth}{P{33mm}YYY}
\toprule
Target & The mandate specifies & Additional sources may provide & Bridges still required\\
\midrule
\(T_1\): reported first determination minus publisher-asserted source publication & No determination or source-publication timestamp record. Event time if the event occurred; determining source. & A venue lifecycle determination timestamp; the publisher's asserted time for the governing source version. & First-event identity; governing version; precision and clock domain of each value.\\
\addlinespace
\(T_2\): collector receipt of determination minus collector receipt of source & Nothing. Receipts are acquisition metadata, not prescribed fields. & Receipts logged by a declared collector in a declared capture mode. & Authenticity and meaning of each received record; designated collector; clock record.\\
\addlinespace
\(T_3\): reported first settlement state minus reported first determination & No settlement-state or determination timestamp record. & Venue lifecycle and REST settlement fields. & Pairing rule; operational meaning of the settlement state; first-event identity.\\
\addlinespace
Physical-transition counterparts of \(T_1\)--\(T_3\) & Publication duties and deadlines, not transition times. & Polling brackets, push receipts, and issuer timestamps. & Persistence and equivalence of the polled predicate; freshness; causal order; clock offsets.\\
\addlinespace
Account credit or action-specific availability (optional) & Nothing account-specific. & Consented account records; venue rules on account routing. & Attribution, reconciliation, and action predicate; compliance and applicability premises for any rule-based bound.\\
\bottomrule
\end{tabularx}
\end{table}

Four qualifications keep this result from being overstated.

\begin{itemize}
\item \emph{Receipts are acquisition metadata.} A collector's receipt time is not a prescribed timestamp field. It bounds a named physical transition only when an authentic record, its meaning, a causal ordering, and a clock bridge justify that implication.
\item \emph{Field absence does not select an output class.} A semantically defined latent target can be partly bounded by other evidence or by structural constraints. An absent issued-value field is unavailable, inapplicable, or semantically unresolved. The class \texttt{unbounded} is reserved for a model-based conclusion that arbitrarily large compatible finite values exist.
\item \emph{No gain is announced in advance.} Additional evidence can be incomplete, contradictory, or ambiguous, and an exactly reported number is not automatically the selected endpoint. Section~\ref{sec:protocol} compares evidence layers with the target, the version, and the assumptions held fixed.
\item \emph{Reported values and physical transitions differ.} A difference of two reported values can be exact as arithmetic and still say little about the transitions they name (Section~\ref{sec:objects}).
\end{itemize}

\subsection{The Guidebook is a reporting schema, not a universal public export}

The Division of Data's Guidebook describes Commission submissions. Its settlement file covers contracts settled on the report date and defines submission metadata separately from the outcome fields of Table~\ref{tab:layers}; corrections replace the affected daily submission \cite[pp.~4, 10--12, 18]{cftc-guide}. Its cover is dated 23 November 2026 and its document history records 27 October 2026 for the same version; we cite the cover.

Consequently, our field mapping treats those definitions as evidence about submitted records, not proof that every public site must expose identical column names or an immutable revision log. Nor is a settlement-flow file an enrollment census: an unresolved listing can be absent for reasons consistent with that file's function.

An identifier naming a source is also not the source's content at the relevant time. To establish a contractual inference, a later analyst may need the source version, the applicable contract rule, and the relevant predicate. Our proposed collection preserves those objects separately. This is a research requirement for the proposed estimand, not an assertion that every object is mandated by the rule.

\begin{table}[htbp]
\centering\small
\caption{From a retained field to a measurement claim. The last column gives our analytical boundary, not additional regulatory duties.}
\label{tab:crosswalk}
\begin{tabularx}{\textwidth}{P{38mm}YY}
\toprule
Retained object & What it can bind & What still needs evidence\\
\midrule
Reported event-time value & A reported value in the event-time field. Its referent is established per venue and outcome. & Source publication, exchange determination, or account availability; the meaning of a time carried on a nonoccurrence record.\\
Determining-source identifier & A locator or source identity. & Relevant content version, admissibility, and first availability.\\
Execution timestamp and price & A reported transaction and its execution clock. & Contemporaneous source knowledge, an executable current quote, or cash release.\\
Submission metadata & The report's stated submission process. & First public posting or an internal decision time.\\
Extra lifecycle fields & Reported venue state times, after semantic binding. & Physical-transition accuracy, revisions, and account-specific effects.\\
Collector receipt and raw bytes & What this collector received, and when. & Earlier global visibility or freshness of a negative state.\\
\bottomrule
\end{tabularx}
\end{table}

\subsection{The implementation date is not a causal experiment}

Public posting of transaction data and reporting of transactional information to the Commission were already conditions of earlier staff relief \cite[conditions (3) and (4) respectively, p.~7]{cftc-letter26}. The Commission also describes prior settlement publication and reporting in its baseline discussion \cite[pp.~77321--22]{cftc-rule}. January 2027 should therefore not be interpreted as a universal transition from no public evidence to public evidence.

Our proposed study asks what can be reconstructed from actual disclosures. It does not identify the causal effect of the rule on settlement speed or transparency. A change in an interface, source, participant mix, or collection method can confound a before/after comparison. A pre-effective technical pilot is useful for testing collection, but does not supply a control group.

\section{Define the economic sentence before subtracting clocks}
\label{sec:objects}

\subsection{Endpoints and predicates}

For contract \(i\), let \(\theta_i\) denote its versioned terms and payoff rule. An endpoint is defined by a predicate, a scope, and a time concept. Table~\ref{tab:clocks} gives examples; it is not a universal state sequence.

\begin{table}[htbp]
\centering\small
\caption{Endpoint vocabulary. The subscripted scope is part of the definition.}
\label{tab:clocks}
\begin{tabularx}{\textwidth}{P{13mm}YP{56mm}}
\toprule
Symbol & Endpoint definition & Binding question\\
\midrule
\(E_i\) & Occurrence of the contract-relevant event. & What counts as occurrence under \(\theta_i\)? Does such an event occur?\\
\(P_{s,v}\) & Publication of version \(v\) by specified source/channel \(s\). & Publisher time, first availability on this channel, or collector observation?\\
\(Q_i\) & First sufficiency of admissible public evidence to evaluate the payoff rule. & Which source universe, vintage, and rule establish sufficiency?\\
\(D_i\) & An exchange determination of the outcome. First and later determinations are distinct events. & Which event in the venue's sequence? State-transition time or response/receipt time?\\
\(S_i\) & A specifically defined venue settlement-state event. & What operational predicate does it assert? First or later?\\
\(C_{i,a}\) & Credit attributable to contract \(i\) in account \(a\). & Is the record contract-specific and reconciled?\\
\(A_{i,a}\) & Attributable proceeds become usable for a specified account action. & Buying power, transferability, and withdrawal eligibility differ.\\
\(R_k\) & Receipt of evidence object \(k\) by the collector. & Which local clock, offset bound, request, and retained payload?\\
\bottomrule
\end{tabularx}
\end{table}

An interval such as \(D_i-P_{s,v}\) describes the gap between a named publication endpoint and determination. It is not automatically \emph{exchange processing time}: the publication may be irrelevant, incomplete, superseded, or one of several sources. Similarly, \(A_{i,a}-D_i\) concerns a particular economic entitlement and action, rather than the exchange's public status alone.

No total order is imposed across Table~\ref{tab:clocks}. A source may revise a value after determination. A contract may permit early determination. A platform may use an admissible source that a particular collector did not watch. A conditional ordering belongs in the evidence record only when justified for that contract and target.

\subsection{Reported times, true transitions, and observation times}

The number returned in an application programming interface (API) field can be exact as a \emph{reported value}, while its relationship to a physical transition is uncertain. We use \(\widetilde D_i\) for a reported determination time and \(D_i\) for the defined transition. A claim about \(\widetilde D_i-\widetilde P_i\) does not become a claim about \(D_i-P_i\) without a clock/semantic bridge.

Logical causal order and wall-clock subtraction are different. The distributed-systems literature makes this distinction explicit \cite{lamport1978}. Here, we preserve clock domain, stated precision, rounding convention when known, and any justified offset/drift bounds. Missing calibration is not replaced by an assumed millisecond accuracy.

For example, a timestamp known to have been floored to a minute implies \(t\in[m,m+60)\) within that timestamp's own clock domain. A physical-transition interval additionally needs the offset/drift and semantic bridge. If the rounding convention is unknown, that particular interval is not justified. A date with an unknown time zone similarly does not justify a unique day in Coordinated Universal Time (UTC). The original representation must survive normalization.

\subsection{Nonoccurrence, revisions, and the source universe}

For a contract asking whether a threshold is ever crossed before a deadline, a negative outcome need not possess an occurrence time of the crossing. Substituting the deadline or the determination time creates a different estimand. Such a target is marked \texttt{not\_applicable}, while a deadline-to-determination target may remain meaningful. The submission schema nevertheless marks its event-time row as required for every outcome code (Section~\ref{sec:layers}). A time carried on a nonoccurrence record is therefore treated as semantically unresolved until its referent is documented.

First public sufficiency and stable sufficiency differ. The distinction has already been developed in prior work \cite{nechepurenko-decidability}. A value selected by a first-release rule may remain contractually decisive even if a statistical agency later revises it. A finalized-vintage rule may require waiting. A current webpage cannot reconstruct all earlier publication states without additional evidence.

Kalshi's \texttt{YOYCPI} contract template, for year-over-year Consumer Price Index (CPI) changes, illustrates a different choice: it selects the source's value at expiration and excludes revisions made after expiration \cite[Underlying and Expiration Value]{kalshi-yoycpi}. This is not automatically a first-release rule; a pre-expiration correction may matter. The template also sets last trading at 08:29 and the expiration time at 08:31 Eastern Time (ET; time zone \texttt{America/New\_York}) on the applicable dates, a latest expiration date three months after the scheduled release, and settlement no later than the day after expiration, subject to outcome review \cite[pp.~1--2]{kalshi-yoycpi}. Neither a first-release rule nor an observed settlement time follows from the template alone. The governing version for each instantiated contract must be retained and applied.

Earliest global public availability is a demanding endpoint. A negative response from one replica does not establish absence from every public channel. Unless coverage and consistency support the global predicate, the study uses a named channel's availability or the collector's first observation and labels it accordingly.

\section{Identification relative to an evidence set}
\label{sec:identification}

\begin{definition}[Compatible histories]
For retained evidence \(o\) and explicitly stated assumptions \(\mathcal A\), let
\[
\HH(o;\mathcal A)=\{h:\ h\text{ satisfies }\mathcal A
\text{ and is compatible with }o\}.
\]
For a target \(L\), let
\[
\HH_L=\{h\in\HH(o;\mathcal A):\ L(h)\text{ is semantically well-defined and finite}\}.
\]
Its conditional identified set is
\[
\II_L(o;\mathcal A)=\{L(h):h\in\HH_L\}.
\]
A point is identified if this set is a singleton. If \(\HH(o;\mathcal A)\) is empty, the evidence and assumptions are incompatible.
\end{definition}

This definition is elementary. Its purpose is to prevent numerical precision from replacing identification. The evidence may determine one target and leave another unbounded.

The set \(\II_L\) is conditional on both endpoints of \(L\) being finite and semantically defined. Whether that condition is established, excluded, or unresolved for a contract is recorded separately, as is the adequacy of the capture process (Section~\ref{sec:status}). An event can exist and be missed, can have not yet occurred by a justified horizon, or can be inapplicable. An empty \(\HH_L\) with a nonempty \(\HH\) is therefore not inconsistent evidence, and a conditional range is not presented as unconditional identification.

\begin{proposition}[A public-record witness for nonidentification]
\label{prop:nonid}
Let \(\Pi_{\mathrm{pub}}\) be the complete public observation map for the chosen mechanism and evidence window. For the same fixed contract, account, and action, suppose two admissible histories \(h_1\) and \(h_2\) have finite, semantically defined values of \(A_{i,a}\) and satisfy \(\Pi_{\mathrm{pub}}(h_1)=\Pi_{\mathrm{pub}}(h_2)\), but \(A_{i,a}(h_1)\ne A_{i,a}(h_2)\). Then the conditional identified set for that account-availability target is not a singleton. The same conclusion holds for an availability-based duration if its other endpoint is finite, semantically defined, and unchanged in the two histories.
\end{proposition}
\begin{proof}
Both histories are compatible with the same observation and, by hypothesis, belong to the finite target domain \(\HH_L\) for \(L=A_{i,a}\). They therefore contribute the two distinct values \(A_{i,a}(h_1)\) and \(A_{i,a}(h_2)\) to the conditional identified set for that observation, and no function of the observation can distinguish them. For the duration, both histories lie in its finite target domain and its two values differ by the same nonzero amount.
\end{proof}

The argument is the two-history construction already used for other finality coordinates \cite{nechepurenko-twomodels,nechepurenko-kalshi,nechepurenko-ris2}; only its application to a regulatory public record and a fixed account target is specific to this paper.

For a constructed example, let the public event and determination records, trade tape, applicable aggregate market data, and public updates be identical. Positions are extinguished under the same public state path; no new trades occur. In one internal payment history, a holder's proceeds become usable five time units after a reference event; in the other, twenty units after it. Only the unreported release of that holder's proceeds differs. If both histories satisfy the chosen mechanism's additional constraints, the public record cannot distinguish their cash-availability targets.

This is a conditional witness, not a claim that every pair of payment schedules is permitted at every venue. The proposition fixes the contract, the account and action, and the observation map; the two histories must be admissible for that same target. Contractual deadlines, account records, or a documented invariant linking a public state to spendable proceeds can narrow the compatible set. A rule specifying outcome and trade information alone does not provide that invariant.

For example, a justified equality \(A_{i,a}=S_i\) identifies \(A_{i,a}\) whenever the defined \(S_i\) is identified. Justified finite bounds on both sides of \(A_{i,a}-S_i\) bound that gap. A one-sided deadline alone does not supply the missing side or establish equality of the two first-transition times.

The observation map for \(O_0\) must include \emph{all} applicable public fields, not a convenient four-column extract. The argument does not depend on ignoring open interest, settlement prices, or other aggregates: those are held fixed in the witness. A real implementation that publicly exposes the relevant account event belongs to a richer observation model and must be evaluated there.

\subsection{Venue rules: routing constraints and what still needs observation}
\label{sec:venue}

Venue rules are one place such a link could come from, so we record what the official rulebooks posted at the cut-off provide for the venue studied in Section~\ref{sec:protocol}. The exchange rulebook defines settlement as the payment owed to entitled holders of a contract held to expiration \cite[p.~11]{kalshi-dcm}. Its collateralization statement is limited to Fully Collateralized Contracts \cite[Rule~6.1(b), p.~61]{kalshi-dcm}. On the settlement date the exchange is to cause or instruct the clearing house to notify members, to debit the settlement account and credit the accounts of in-the-money holders following any applicable holding period, and to remove the contracts; the credit is routed to a self-clearing member's own account, or to the futures commission merchant (FCM) customer account for an FCM's customer \cite[Rule~6.3(d), p.~62]{kalshi-dcm}. The clearing-house rulebook draws the same distinction: the amount payable on expiration settlement is transferred to the self-clearing member's account, or to the FCM customer account so that the FCM, which bears that responsibility, can credit its customer \cite[Rule~6.2(C), p.~50]{kalshi-klear}. Before settlement the exchange may open an outcome review, with a committee decision due within 24 hours and settlement on the date of that decision \cite[Rule~7.1, p.~64]{kalshi-dcm}.

These provisions are obligations and routing rules. Under stated applicability, compliance, time-zone, and endpoint premises, a date-level relation between the settlement date and the credit to a self-clearing member's account can enter a certificate as an assumption with its provenance. The provisions do not by themselves establish that an obligation was met in a given case, when an interface state changed, what a given timestamp operationally denotes, or when proceeds became usable for a specific action. For an FCM's customer the exchange and clearing rules reach the FCM customer account; the customer's own credit depends on the FCM. The venue's settlement-record documentation associates its settled time with settlement and payout processing and limits that endpoint to direct member accounts \cite{kalshi-settlements}; that is a field description with an access scope, not an attestation of action-specific availability. Terminology alone does not identify \(A\), \(C\), and \(S\).

Different account routes illustrate heterogeneity across holders. They are not two admissible histories for one fixed account and action, and so they do not by themselves instantiate Proposition~\ref{prop:nonid}; the rulebooks do not independently prove such a witness. The generic contract template also refers to rulebook clauses by numbers that no longer align with the posted rulebook's numbering for outcome review and indeterminate payouts \cite[p.~2]{kalshi-yoycpi}. We record that version mismatch, bind each enrolled contract to the rules that actually govern it, and neither renumber the reference nor infer a legal conflict.

\subsection{Refinement and the limit of absence}

Adding sound evidence or assumptions can only shrink \(\HH\), and therefore its target image. But this does not justify adding a convenient assumption. In particular:
\begin{itemize}
\item a missing public field is not proof that the venue lacks the corresponding internal state;
\item a missed collector observation is not proof that no disclosure occurred;
\item a finite upper bound on a duration is not its realized value;
\item an institutional settlement state is not an account-specific action predicate without a documented link;
\item the evidence examined may fail to establish a bound without showing that none exists: other applicable rules or account constraints can still restrict the identified set.
\end{itemize}

For a single nonnegative amount \(c\) released once at \(A\), the constructed blocked-capital exposure relative to \(D\) is \(K=c(A-D)_+\), measured in currency-time. A valid interval for \(A-D\) propagates through this monotone function. It does not estimate default loss, trading profit, an interest rate, or a universal capital charge. Multiple partial credits and reversals require a path-valued model, outside the scalar model considered here.

\section{An evidence procedure with exact bounds}
\label{sec:procedure}

\subsection{The certificate}

An evidence certificate in this paper is a structured research record, not a regulatory certification or a claim that the data are authentic by construction. It records:
\begin{enumerate}
\item contract identity, terms/version hash, payout predicate, target account/action if relevant, and the endpoint pair;
\item each endpoint's semantic type: reported value, asserted transition, observed state, publication on a named channel, or collector receipt;
\item original source object and locator, retained-byte hash, capture times, clock domain, access class, and precision;
\item admissibility decisions, causal bridges, and assumptions about monotonicity, consistency, cache age, and coverage;
\item temporal constraints with provenance, and any unresolved semantic alternatives;
\item output class, interval endpoints and openness, and whether bounds concern only the temporal model or all admissible histories.
\end{enumerate}

The audit record joins the evidence certificate to the resulting target range, its classification and its assumptions. A numerical interval is not interpreted separately from the retained objects and semantic decisions that support it.

A hash detects byte changes relative to retained bytes; it does not independently prove when those bytes were public. An external dated deposit can support an existence bound, but does not retrospectively establish a webpage's original publication time.

The procedure first determines whether the target is applicable and semantically bound. If not, it is classified as \texttt{not\_applicable} or as having \texttt{unresolved\_semantics}. Only then are supported temporal constraints formed. These semantic decisions require an analyst's assessment of the evidence; a field's name alone does not establish its meaning.

\subsection{What a stale negative observation can establish}

Fix a predicate and let \(z(t)=\mathbf 1\{t\ge\tau\}\): the predicate is false before \(\tau\) and true from \(\tau\) onward. Observation \(j\) reports \(z(s_j)\) for some as-of time \(s_j\in[\ell_j,u_j]\). The as-of interval must describe the state actually served, including cache age and clock uncertainty. Earlier work brackets a state change between two snapshot retrieval times \cite[Section~3]{nechepurenko-kalshi}; the statement below adds interval-valued as-of times.

\begin{proposition}[Monotone transition with interval as-of evidence]
\label{prop:bracket}
Suppose a finite transition time \(\tau\in\RR\) exists, the reports are truthful for the same predicate \(z\), and there are no further constraints on \(\tau\). Let \(N\) and \(Y\) index the negative and positive observations.

\textup{(i)} Whatever joint restrictions hold among the as-of times,
\begin{equation}
\tau\in\left(\max_{j\in N}\ell_j,\ \min_{j\in Y}u_j\right],
\label{eq:bracket}
\end{equation}
where an empty collection gives an unbounded side.

\textup{(ii)} If every vector in the product \(\prod_j[\ell_j,u_j]\) is a jointly feasible vector of as-of times, the set in \eqref{eq:bracket} is exactly the set of compatible finite transition times.

The set is empty if its finite lower endpoint is at least its finite upper endpoint.
\end{proposition}
\begin{proof}
A negative observation requires \(s_j<\tau\), hence \(\ell_j\le s_j<\tau\). A positive observation requires \(s_j\ge\tau\), hence \(\tau\le s_j\le u_j\). This gives (i). For (ii), take \(\tau\) in the set and choose \(s_j=\ell_j\) for \(j\in N\) and \(s_j=u_j\) for \(j\in Y\); the product assumption makes this vector feasible, and every report is then truthful.
\end{proof}

If a negative response arrives at time \(100\), but its state can be as old as time \(95\), it supplies \(\tau>95\), not \(\tau>100\). A positive observation whose latest possible as-of time is \(112\) supplies \(\tau\le112\). The valid bracket is \((95,112]\).

Three scope conditions matter in use. First, the product condition in (ii) is a joint-feasibility condition, not a claim of statistical independence, and it is sufficient rather than necessary: with dependent as-of witnesses the bracket remains a valid outer bound, and it is exact whenever each candidate transition in it admits jointly feasible witnesses. Second, the statement is conditional on a finite transition. When there are no positive observations, the possibility that no finite transition occurs can also remain compatible. That possibility is recorded on the endpoint-existence axis (Section~\ref{sec:status}), separately from an unbounded range of finite \(\tau\); the temporal model uses finite endpoint variables and does not form a difference involving an infinite value. Third, without a finite cache-age bound a negative response may provide no finite lower bound, while a truthful positive observation on a genuinely public path still gives a causal upper bound on availability no later than its receipt, after clock uncertainty is allowed.

The proposition does not apply to a predicate that can revert, or to independently unrelated replicas treated as one authoritative state. The lower-bound argument does not transfer from one replica to earliest global publication without an additional coverage/consistency premise. First occurrence and stable occurrence require different constructions.

\subsection{Classical difference constraints}

Supported temporal relations can often be written
\begin{equation}
x_j-x_i\le b_{ij}
\quad\text{or}\quad
x_j-x_i<b_{ij}.
\label{eq:edges}
\end{equation}
Absolute intervals use a reference node \(x_0=0\). A graph edge \(i\to j\) of weight \(b_{ij}\) represents an upper bound on \(x_j-x_i\) and is called strict or weak accordingly. For weak constraints only this is a simple temporal problem \cite{dechter1991}: the system is feasible exactly when the graph has no negative cycle, and the range of \(x_j-x_i\) is
\begin{equation}
-d(j,i)\ \le\ x_j-x_i\ \le\ d(i,j),
\label{eq:range}
\end{equation}
where \(d(i,j)\) is the minimum weight of a path from \(i\) to \(j\). The treatment of strict constraints below is a transparent extension of that reasoning, included so the argument is complete; it is not a new shortest-path theorem.

\begin{lemma}[Feasibility with strict constraints]
\label{lem:feasible}
A finite system of weak and strict difference constraints is feasible if and only if its graph has no negative cycle and no zero-weight cycle containing a strict edge.
\end{lemma}
\begin{proof}
Summing the constraints around a cycle \(C\) gives \(0\le w(C)\), and \(0<w(C)\) if \(C\) contains a strict edge; this proves necessity. Conversely, every cycle decomposes into simple cycles, of which there are finitely many, and each simple cycle with \(k(C)\ge1\) strict edges has \(w(C)>0\). Choose \(\varepsilon>0\) with \(\varepsilon<w(C)/k(C)\) for every such cycle and replace each strict bound \(b\) by the weak bound \(b-\varepsilon\). Cycles without strict edges keep their nonnegative weight, and the others have weight \(w(C)-k(C)\varepsilon>0\). The weak system has no negative cycle and is feasible by the classical criterion. Each of its solutions satisfies \(x_v-x_u\le b-\varepsilon<b\) on every strict edge and so solves the original system.
\end{proof}

\begin{proposition}[Sound projection and the sharpness qualification]
\label{prop:graph}
Let \(L=x_j-x_i\) with \(i\ne j\) be a specified temporal-difference target, and let \(\GG\) be the nonempty feasible set of the supplied finite difference constraints.

\textup{(a)} The range of \(L\) over \(\GG\) is an interval with supremum \(d(i,j)\) and infimum \(-d(j,i)\), where a missing path gives an unbounded side.

\textup{(b)} A finite supremum is attained if and only if no minimum-weight path from \(i\) to \(j\) contains a strict edge; the infimum is treated symmetrically.

\textup{(c)} If \(\GG\) contains the time-vector projection of every history in \(\HH_L\), the range in \textup{(a)} contains \(\II_L(o;\mathcal A)\). The two coincide if and only if every value in that range is realized by an admissible history.
\end{proposition}
\begin{proof}
\emph{Extrema.} Let \(\overline{\GG}\) be the feasible set of the weak relaxation and fix \(x^\ast\in\GG\). For \(y\in\overline{\GG}\) and \(\lambda\in(0,1]\), the point \((1-\lambda)y+\lambda x^\ast\) satisfies every weak constraint and satisfies every strict constraint strictly, so it lies in \(\GG\); it tends to \(y\) as \(\lambda\downarrow0\). Hence \(\overline{\GG}\) is the closure of \(\GG\), and \(L\) has the same supremum and infimum on both. By the classical result for weak systems, these are the bounds in \eqref{eq:range} whenever the corresponding paths exist.

\emph{Attainment.} Let \(d=d(i,j)\) be finite. If some minimum-weight path contains a strict edge, summing its constraints gives \(x_j-x_i<d\) on \(\GG\). Otherwise add the weak constraint \(x_i-x_j\le-d\). Every new simple cycle consists of that edge and a simple path from \(i\) to \(j\), so its weight is at least \(0\), with equality only for minimum-weight paths, none of which contains a strict edge. By Lemma~\ref{lem:feasible} the augmented system is feasible, and each of its solutions has \(x_j-x_i=d\).

\emph{Unboundedness.} Suppose \(j\) is not reachable from \(i\), and let \(R\) be the set of nodes reachable from \(i\). For \(M>0\) add \(M\) to every coordinate of \(x^\ast\) outside \(R\). No constraint edge leaves \(R\). On an edge from outside \(R\) into \(R\) the constrained difference decreases by \(M\), and all other differences are unchanged, so the new point is feasible and \(x_j-x_i\) has grown by \(M\). A common translation restores the origin if needed.

\emph{Range.} \(\GG\) is an intersection of half-spaces and therefore convex, so its image under the linear map \(L\) is an interval, determined by its extrema and their attainment. This proves (a) and (b). Part (c) follows by set inclusion and projection, and the equality condition is the definition of both sets coinciding.
\end{proof}

The path bounds \(d\) can be computed by Floyd--Warshall closure on pairs consisting of a value and a strictness indicator, with a strict bound ranked as tighter than a weak bound of equal value. Path composition adds the values and retains strictness if either component is strict. Thus the indicator attached to \(d(i,j)\) records whether some minimum-weight path contains a strict edge. A negative diagonal entry, or a zero entry marked strict, signals infeasibility by Lemma~\ref{lem:feasible}. The closure requires \(O(n^3)\) arithmetic operations for \(n\) nodes. For \(i=j\), the query returns the attained singleton \(\{0\}\) whenever the supplied graph is feasible; inconsistent graphs remain classified as \texttt{inconsistent}.

Part (c) matters in practice. A numerically tight graph bound may still be an outer bound for the economic system. Disjunctive source choices, revisions, account netting, and partial-credit paths may require separate models. A bound established for the supplied temporal model does not by itself establish the extension condition in Proposition~\ref{prop:graph}(c).

\subsection{Shared clocks and semantic alternatives}

Suppose two timestamps read \(100\) and \(130\) on the same stable clock with unknown offset \(\delta\in[-5,5]\). The absolute times lie in \([95,105]\) and \([125,135]\), but their difference is exactly \(30\). Treating the endpoint intervals as independent produces the valid but unnecessarily loose bound \([20,40]\). A justified shared-offset model retains \(x_D-x_P=30\). Clock drift or independently corrected timestamps can invalidate this equality.

If an ambiguous field might mean occurrence or determination, the appropriate output is \texttt{unresolved\_semantics}, or separate explicitly named conditional models. Selecting whichever interpretation produces the smallest delay is inadmissible. If several models are retained, their target sets form a union, which need not be a single interval; the procedure treats one conjunction of difference constraints at a time.

\subsection{Output classes and separate status axes}
\label{sec:status}

\begin{table}[htbp]
\centering\small
\caption{Numerical reconstruction outputs. They describe the supplied evidence/model, not legal compliance.}
\label{tab:outputs}
\begin{tabularx}{\textwidth}{P{39mm}Y}
\toprule
Output & Meaning\\
\midrule
\texttt{point} & One target value under the supplied temporal model.\\
\texttt{bounded} & A finite non-singleton interval, with endpoint openness preserved.\\
\texttt{one\_sided} & Only a finite lower or upper bound.\\
\texttt{unbounded} & Neither side is finitely bounded by the supplied relations.\\
\texttt{inconsistent} & Evidence or assumptions imply incompatible temporal constraints.\\
\texttt{unresolved\_semantics} & The endpoint meaning or evidence-to-predicate mapping is not established.\\
\texttt{not\_applicable} & The requested endpoint does not exist for this defined case.\\
\bottomrule
\end{tabularx}
\end{table}

These classes describe the compatible range of a duration under a supplied model. They are related to, but not the same thing as, the observation grades that earlier work assigns to individual finality coordinates \cite{nechepurenko-twomodels,nechepurenko-ris2}; no one-to-one mapping between the two is claimed.

Numerical reconstruction is one of four axes that the study records separately, because similar-looking labels on different axes mean different things.

\begin{table}[htbp]
\centering\small
\caption{Four separate record axes for a contract and target.}
\label{tab:axes}
\begin{tabularx}{\textwidth}{P{34mm}P{52mm}Y}
\toprule
Axis & Values & What it is not\\
\midrule
Regulatory treatment evidence & Treated as covered by the DCM; treated as not covered; treatment unknown. & A legal determination of coverage.\\
\addlinespace
Capture coverage & Captured; capture gap; capture unknown. & Evidence that an event did or did not occur.\\
\addlinespace
Endpoint existence & Established; not reached by a justified final as-of time (right-censored); not applicable; unresolved. An endpoint already reached at the identity freeze is \emph{prevalent}. & A statement about whether the collector was watching.\\
\addlinespace
Numerical reconstruction & The classes of Table~\ref{tab:outputs}. & Any of the three statuses above.\\
\bottomrule
\end{tabularx}
\end{table}

A target may be right-censored by a justified observation window, or its capture may simply be unknown because monitoring failed. These two situations must not be collapsed into one missing-value code.

\section{Constructed examples and numerical checks}
\label{sec:verification}

\subsection{Adversarial examples}

Table~\ref{tab:examples} summarizes the reference cases. All times are arbitrary constructed units. None is a measured venue delay, evidence of noncompliance, or an estimate of real market performance.

\begin{table}[htbp]
\centering\small
\caption{Twelve constructed cases.}
\label{tab:examples}
\begin{tabularx}{\textwidth}{P{10mm}YP{39mm}}
\toprule
Case & Supplied evidence and target & Output\\
\midrule
C01 & Fixed public determination; toy mechanism assumes private availability no earlier than determination. & \(A-D\in[0,\infty)\)\\
C02 & \(P\in[100,104]\), \(D\in[130,136]\), independent feasible endpoints. & \(D-P\in[26,36]\)\\
C03 & Negative state as of \([95,100]\), positive as of \([109,112]\). & \(\tau\in(95,112]\)\\
C04 & Same persistent predicate requires \(\tau>100\) and \(\tau\le100\). & \texttt{inconsistent}\\
C05 & Positive as-of upper bound \(112\); the negative observation has no justified finite age bound. & \(\tau\le112\)\\
C06 & Times read \(100,130\); common stable offset in \([-5,5]\). & \(D-P=30\)\\
C07 & \(E\in[60,120)\), \(D\in[130,131)\), independent feasible endpoints. & \(D-E\in(10,71)\)\\
C08 & Occurrence time requested for an event that did not occur. & \texttt{not\_applicable}\\
C09 & Generic balance-update field offered as contract-specific spendability time. & \texttt{unresolved\_semantics}\\
C10 & Target endpoints have no linking constraints. & \texttt{unbounded}\\
C11 & Exact rational bounds \(1/3<X\le2/3\). & \(X\in(1/3,2/3]\)\\
C12 & Constraints contain a negative cycle. & \texttt{inconsistent}\\
\bottomrule
\end{tabularx}
\end{table}

C02 is the contrast range of two independent endpoint intervals, a form already used in earlier work \cite[Section~5]{nechepurenko-twomodels}. C08 and C09 illustrate semantic classifications supplied by an analyst; the temporal constraints alone do not establish these meanings. C11 retains exact rational arithmetic rather than rounding to a floating-point value.

A separate accounting-model check releases \(100\) units at minute \(20\) into an account with zero free cash: payout-funded order size is zero at minute \(5\) and \(100\) at minute \(21\). It illustrates the distinction between a known outcome and usable proceeds, executes no order, and says nothing about any real venue's schedule.

\subsection{Numerical consistency checks}

Internal calculations using exact rational arithmetic checked the temporal bounds against direct enumeration on the finite classes described below. These checks supplement the proofs; they do not establish arbitrary-input correctness, source authenticity, or an empirical claim. Enumeration was exhaustive over the stated assignments within each sampled system, not over all possible systems.

\begin{itemize}
\item \emph{Named cases.} The calculated outputs agree with the twelve constructed cases in Table~\ref{tab:examples}. The semantic classifications in C08 and C09 are supplied by the analyst.
\item \emph{Closed systems.} For \(120\) sampled systems with an anchored origin, three variables in \([0,6]\), and integer difference bounds, all \(343\) integer assignments per system were enumerated (\(41{,}160\) in total). There were \(63\) feasible and \(57\) infeasible systems. All \(1{,}008\) ordered endpoint queries on the feasible systems matched the enumerated extrema: \(756\) non-self queries and \(252\) self-queries.
\item \emph{Strict systems, three nodes.} For \(800\) sampled integer-bound systems with an anchored origin and two variables in \([0,2]\), all \(81\) quarter-grid assignments per system were examined for feasibility and endpoint attainment. Weak-relaxation extrema were obtained from the integer grid. There were \(63\) feasible and \(737\) infeasible systems, \(76\) of them infeasible solely because of strictness. All \(567\) ordered queries on feasible systems agreed; \(189\) are self-queries, and \(210\) of the \(378\) others have an open endpoint.
\item \emph{Strict systems, four nodes.} A separate enumeration examined fifth-grid assignments for \(1{,}500\) sampled integer-bound systems with an anchored origin and three variables in \([0,3]\). There were \(752\) feasible and \(748\) infeasible systems, \(331\) of them infeasible solely because of strictness. All \(9{,}024\) non-self endpoint queries agreed, including \(5{,}954\) with an open endpoint.
\item \emph{Scale consistency.} Results for \(4{,}800\) queries with bounds \(k/6\) agree, after rescaling, with the same systems scaled by six. This is an internal consistency comparison, not an independent reference calculation for rational inputs.
\item \emph{Proposition~\ref{prop:bracket}.} For \(3{,}000\) sampled collections of closed as-of intervals, the bracket agrees with direct search over a bounded grid of candidate transitions. This enumeration does not establish the unbounded tails or arbitrary real inputs.
\end{itemize}

The finite grids used for strict constraints are sufficient for these specific classes. On \(n\) nodes with integer edge bounds, a simple cycle has at most \(n\) edges. In a feasible system, every cycle containing a strict edge has positive integer weight. Replacing each strict bound \(b\) by the weak bound \(b-1/(n+1)\) therefore leaves all cycle weights nonnegative. The resulting anchored difference system admits a feasible potential on the \(1/(n+1)\) grid, within the included box constraints. Weak-relaxation extrema are integer-valued, and imposing equality at such an extremum preserves integer bounds, so the same grid decides attainment. This justifies the quarter-grid and fifth-grid checks; it does not assert that those grids suffice for arbitrary rational bounds or larger systems.

\section{Part II: a proposed prospective implementation audit}
\label{sec:protocol}

\subsection{Status, scope, and dates}

The following is a \emph{proposed protocol}. It has not been preregistered, and no post-effective observations have been obtained. A dated, hashed protocol and operational configuration must be deposited before core collection. Subsequent changes must be logged.

Earlier public work reports infrastructure for capturing venue lifecycle messages and official source releases \cite{nechepurenko-kalshi,nechepurenko-decidability}. No collection infrastructure was deployed for the present study. The present protocol defines a separate prospective cohort; the implementation version and any reused components must be documented before activation, and earlier captures are not observations from this cohort.

The proposed primary series is Kalshi contracts on headline annual CPI under the relevant YOYCPI rule family, conditional on verifying the actual listed contract terms and the coverage evidence of Section~\ref{sec:enrollment}. The current official template points to the twelve-month change in the all-items Consumer Price Index for All Urban Consumers (CPI-U) published by the Bureau of Labor Statistics (BLS) and contains explicit vintage and trading/expiration provisions \cite{kalshi-yoycpi}. This document is a feasibility reference, not a substitute for each future contract's governing version.

The proposed enrollment window is
\[
[\,\text{2027-01-29T00:00Z},\ \text{2027-04-29T00:00Z}\,),
\]
with an administrative evidence cut-off of \texttt{2027-05-29T00:00Z}. The date boundary is a study convention, not a statement about the legal instant of effectiveness.

As published in the BLS calendar checked on 30 November 2026, the three baseline CPI release clusters are 11 February, 10 March, and 13 April 2027, at 08:30 ET, for the January, February, and March reference months respectively \cite{bls-calendar}. We write \(T^{\mathrm{rel}}\) for a baseline scheduled release time. The proposal freezes this release cohort before outcomes. Delays, cancellations, and changes in schedule remain recorded cases; they do not trigger outcome-dependent replacement.

Three releases support a descriptive case series, not a precisely estimated population latency distribution. Strikes within each release are correlated; independence across releases is not assumed.

\subsection{Enrollment and coverage evidence}
\label{sec:enrollment}

For each baseline release, freeze all eligible listed strikes found by the planned family/rule query \(24\) hours before \(T^{\mathrm{rel}}\). The operational query must be registered before use. A schedule revision does not silently move this identity freeze. Retain query parameters, all pages, raw responses, terms, and identifiers. Contracts found later are reported as late discoveries outside the frozen primary set. Contracts whose endpoint is prevalent at the freeze are retained with that status in the enrollment ledger; transition analyses report their eligibility separately.

Enrollment is based on this pre-outcome candidate universe. It must not condition on a known payout, convenient trade history, a visible settlement record, or successful later capture, and a later completed settlement publication is not the only route into the universe. An explicit empty cohort or unavailable listing is reportable. A subsequently found settlement-only record does not silently enlarge the original denominator. An unexpectedly early source release before the identity freeze invalidates prospective enrollment for the affected case; that failure remains in the baseline ledger.

Coverage under \S\,16.03(a) is assessed against a stated evidence standard (Table~\ref{tab:coverage}). The resulting label is operational. ``Treated as covered by the DCM'' means that admissible evidence exists for every element, with the swap-status element resting on the DCM's own documented treatment; it is not an independent legal determination. Where evidence for any element is missing, the label is ``treatment unknown'', and those contracts stay in the cohort and in every denominator. Later reporting can update the label; it cannot change the frozen cohort or remove unresolved markets from view.

\begin{table}[htbp]
\centering\small
\caption{Admissible evidence for the elements of \S\,16.03(a).}
\label{tab:coverage}
\begin{tabularx}{\textwidth}{P{48mm}Y}
\toprule
Element & Admissible evidence\\
\midrule
(1) Swap status under the cited statutory provisions & The DCM's documented product and reporting treatment of the contract: its product filing, and its own reporting or publication of the contract under the \S\,16.03 regime.\\
\addlinespace
(2) DCM listing and DCO clearing & The venue's listing record for the instantiated contract and the governing clearing provisions.\\
\addlinespace
(3) Fully collateralized position & The governing rulebook and contract terms for the contract's category.\\
\addlinespace
(4) Binary or variable payout structure & The instantiated contract terms and payout fields.\\
\bottomrule
\end{tabularx}
\end{table}

Before activating the core, complete one technical shakedown on the next feasible scheduled CPI release in December 2026 or January 2027. Choose and document that pilot before its outcome. Its role is to test capture, timestamps, and schema binding; it is separate from the core results. If deployment is late, use a dated prospective amendment before any newly enrolled outcome. Keep missed baseline cases and the original plan visible; do not silently move the cohort or cut-off, or backfill a prospective label onto historical data.

\subsection{Collection layers and capture scopes}
\label{sec:capture}

The collector combines permitted public market-data capture with the named primary-source channel and public disclosure artifacts, and a lifecycle listener when legitimately available. At the cut-off the venue's market documentation warns that cached market responses can lag the exchange, and the market schema inspected carries settlement fields and a settlement timer but no determination timestamp \cite{kalshi-market}. Its lifecycle channel documents determination and settlement fields in whole seconds and a separate sending timestamp, and requires an authenticated connection \cite{kalshi-lifecycle}. These are documented capabilities, not evidence of actual capture or of first-event completeness, and a sending time is not a determination time.

Two operational scopes follow and are kept distinct.
\begin{itemize}
\item \emph{Mandatory-field and public-evidence reconstruction audit.} Public REST capture, the source channel, and public reporting artifacts suffice. This scope locates each public disclosure and governing source version, runs the diagnostic of Section~\ref{sec:f0} with whichever candidates exist, retains REST settlement fields, and forms polling brackets for named status predicates.
\item \emph{Lifecycle-defined contrasts.} Estimating \(T_1\), \(T_3\), or the push form of \(T_2\) requires the actual endpoint evidence or a justified alternative bound. Under REST-and-source capture alone the reported-value forms of \(T_1\) and \(T_3\) are expected to be unavailable. That is a design limitation known in advance, not an empirical finding.
\end{itemize}

The activation gate for a lifecycle-based endpoint is demonstrated capture capability and adequate evidence for that endpoint's identity: subscription and sequence scope, starting state, reconnects, duplicates, event ordering, and any replay or history guarantee. Two separately connected listeners are a useful resilience measure. They are not proof of independent failures or of complete history: their union can be complete when neither session is gap-free, and two apparently gap-free sessions can both miss an earlier event. Missingness is assessed per market and target, and shared release-level outages are then reported as such. A missing message for one market does not invalidate the others.

Use REST snapshots alongside the listener and preserve request start, receipt finish, Hypertext Transfer Protocol (HTTP) headers and cache metadata, and raw bytes. A polling bracket (Proposition~\ref{prop:bracket}) is valid only for the predicate actually polled. Using first entry into a set of statuses to bound first determination requires persistence of that status-set predicate and either equivalence of its transition to the selected determination or an explicit temporal bridge; a list of statuses that looks monotone is not enough. The caching notice is qualitative and is not a certified per-response freshness bound. Known server or as-of metadata and any justified cache-age bound are retained; a negative response without sufficient freshness need not supply a finite lower bound, while a truthful positive observation can still supply a causal upper bound under the stated channel and clock assumptions.

Archive the settlement timer and its changes together with the close, expected-expiration, latest-expiration, and early-close fields. A value archived at enrollment is not automatically the value governing a later determination cycle. No determination time is derived by subtracting a timer from a settlement time: that would need an applicable same-cycle relation between the two events, not merely a documented timer field. No timer residual is a planned target.

For the BLS release, retain the original response and the content version actually used to evaluate the contract, not only a later reformatted table. Monitor a predeclared official channel. Label collector first-seen time separately from any stated publication time and from earliest publication across all channels.

The proposed market REST budget is one aggregate request per second, cycling through the frozen tickers from ten minutes before to thirty minutes after \(T^{\mathrm{rel}}\), then one snapshot per market per minute through 24 hours, hourly through seven days, and daily through the cut-off. With \(M\) separately requested markets a nominal cycle takes \(M\) seconds; it is not one-second precision per market. The source channel has a proposed five-second cadence around release with slower follow-up on a separately frozen schedule. These are research choices subject to verified access limits and server instructions, and they are frozen before the core. A missed cadence is logged as a capture gap, not concealed through interpolation.

Archive daily public reporting artifacts through the administrative cut-off. Raw UTC times should be accompanied by a monotonic local clock, clock-synchronization diagnostics, time-zone conversion rules, and source-side precision. An asserted synchronized host is not automatically a certified subsecond error bound.

\subsection{Endpoint versions, pairing, and targets}
\label{sec:targets}

Durations are computed only after the selected events are bound. The venue's actual event types, identifiers, ordering, and revisions are preserved as received.

\emph{First determination.} The scientific endpoint \(D^{(1)}_i\) is the venue's first determination of market \(i\), and \(\widetilde D^{(1)}_i\) is the determination time carried by the lifecycle message for that event. The earliest-captured message of type \texttt{determined} is recorded separately. It is designated the first event only if retained history and coverage establish that identity, for example continuous sequence coverage from an observed pre-determination state. Otherwise first-event identity is unestablished: the first-determination contrasts have capture status unknown, and any contrast on the earliest-captured event is reported under its own label. A disputed or amended status is recorded as received; it is not automatically a new determination.

\emph{First settlement state.} \(S^{(1)}_i\) is the first qualifying settlement-state event after \(D^{(1)}_i\). Later reviews, determinations, and settlement-state events are retained separately. A REST settlement field is a current-value field: it is used for \(\widetilde S^{(1)}_i\) only when retained snapshots or a matching lifecycle record show that it reports that first event. A first determination is never paired with a latest or silently overwritten settlement value. A last or final variant would need a fixed observation horizon or a supported absorbing premise and is not a primary target. Two REST snapshots alone do not establish first-settlement identity. Retained history or an explicit, justified bridge must establish that the timestamp denotes the first qualifying settlement after the selected determination, accounting for any resets and ruling out a missed earlier qualifying settlement. Retain that bridge and its assumptions with the certificate. Otherwise record the earliest-captured REST settlement separately and leave \(\widetilde S^{(1)}_i\) unestablished; do not substitute that observation into \(T_3\).

\emph{Governing source version.} \(v^\ast\) is the source version that stands in the stated relationship to the selected determination under the governing contract. A later revision does not replace the version supporting an earlier determination.

Three primary contrasts are fixed:
\[
T_1=\widetilde D^{(1)}_i-\widetilde P_{s,v^\ast},\qquad
T_2=R_{D,i}-R_{P,s,v^\ast},\qquad
T_3=\widetilde S^{(1)}_i-\widetilde D^{(1)}_i .
\]
\(T_1\) uses a justified publisher-asserted publication time, not a scheduled release label. \(T_2\) is a collector-relative lead/lag within the declared monitoring window, not exchange processing delay. Its primary form uses one designated collector and that collector's push receipt of the first qualifying determination message and its first qualifying source receipt. REST first sightings are a separately labeled variant, and a second collector's times are reported as collector-specific values; push receipts and polled sightings are never pooled, and the rule is fixed before observations. \(T_3\) is venue-reported settlement state minus determination. Each target has its own evidence requirements and denominator. Stronger physical-transition counterparts are secondary and require explicit bridges. Account availability is an optional fourth target, never a renaming of \(T_3\).

\(T_3\) belongs to the same family of determination-to-public-endpoint contrasts reported for a large pre-rule population in earlier work \cite{nechepurenko-kalshi}. We do not call the two identical: first or last determination, settlement version, endpoint meaning, and population would first have to be aligned.

Negative contrasts remain visible. Source-path differences, collection latency, clock error, revisions, early determination, or a mapping failure may explain them; they are neither clipped to zero nor interpreted as information leakage without further evidence.

\subsection{A temporal-compatibility diagnostic for the published event time}
\label{sec:f0}

The diagnostic \(F_0\) asks which clocks a published event-time value is compatible with. It is a classification, not a duration target, and it is prespecified.

For each frozen contract with a published event-time value, take the value's justified precision interval in its own clock domain. Compare it with each candidate that is actually available for that contract, each with its own precision interval: an independently documented occurrence time, the scheduled release time, the publisher-asserted publication time of the governing source version, the applicable expiration time, the reported first determination, and the reported first settlement state. A candidate is \emph{compatible} if equality of the two times is feasible under the justified clock bridge, the precision intervals, and any retained joint restrictions; it is \emph{incompatible} if those constraints rule out equality, and \emph{not comparable} if the candidate, its precision, or the required bridge is unavailable. In the absence of additional joint restrictions, this reduces to intersection of the bridged intervals. The diagnostic is applied to a consistent evidence model; inconsistent evidence is recorded as such and is not read as support for any interpretation. The output retains every compatible candidate, the case in which none is compatible, and the not-comparable list. A coarse value can be compatible with several clocks at once.

A separate documentary semantic assessment records what the rule, the venue's documentation, and the governing contract say the field denotes. Compatibility cannot establish field identity, and a scheduled time or a collector receipt is never substituted for actual publication. The crosswalk that separates mandatory from additional fields, the candidate list, and the comparison rule are frozen before core outcomes. The rule uses only stated precision, justified clock bounds, and retained joint restrictions; no tolerance is chosen after seeing which interpretation looks favorable.

For CPI contracts, bind the occurrence candidate from the instantiated governing terms and source semantics before core collection. If these define only a periodic aggregate with no separate point-occurrence endpoint, record \emph{not applicable} on the endpoint-existence axis and \emph{not comparable} in \(F_0\), retaining that reason. An unresolved endpoint meaning or missing timing evidence is recorded as such, not treated as proof of inapplicability. Neither reference-period close nor BLS publication is substituted for an independent occurrence endpoint.

\subsection{Denominators, statuses, and the observation horizon}

The primary analysis is a field-and-target reconstruction audit. For every frozen contract, report:
\begin{enumerate}
\item whether its public disclosure and governing source/version can be located;
\item which endpoints have defensible bindings and at what precision;
\item the \(F_0\) classification and the separate semantic assessment;
\item for each named target, its numerical output class and, separately, its treatment, capture, and endpoint-existence statuses (Table~\ref{tab:axes});
\item revisions observed and reasons for any unavailable or censored target.
\end{enumerate}

For each of \(T_1,T_2,T_3\), report every output class against the full frozen market count, plus conditional counts against the stated target-applicable subset and the number of contributing release clusters. Do not substitute a complete-pair denominator for the enrollment denominator. Summarize each release cluster before any pooled contract view. Any across-release summary weights releases equally; market-weighted summaries are secondary. Keep interval widths as well as their locations; an interval midpoint is not an observed delay.

To measure what additional evidence contributes, first retain the actually observed mandatory-field subset \(B_0\), then \(B_1=B_0\cup\{\text{additional public evidence}\}\), and optionally \(B_2=B_1\cup\{\text{account evidence}\}\). For a fixed well-defined target, version, and assumptions, the compatible target sets satisfy \(\II(B_2)\subseteq\II(B_1)\subseteq\II(B_0)\). Report when extra evidence changes an output class or narrows a finite interval, and report equally when it is incomplete, contradictory, or ambiguous. A reported value that newly appears in a layer is not automatically the selected endpoint. Semantic adjudication improvements are reported separately; they must not be disguised as narrower bounds on an unchanged target. No ratio of interval widths is formed when a width is zero or unbounded.

The generic template's latest expiration dates for the 10 March and 13 April releases are 10 June and 13 July 2027, after the cut-off. This creates possible incomplete follow-up for those clusters, although many contracts may settle much earlier. It does not classify any record automatically. If a persistent state is validly observed not to have occurred by a known final as-of time, the target can be right-censored there. An outage, an absent field, or the calendar alone gives capture status unknown, not censoring. In a small case series, publish the individual evidence table rather than fit a survival distribution whose censoring assumptions have not been established.

No causal regulatory-effect estimate, venue ranking, profitability claim, or general calendar-time precision claim is planned. Optional employment or jobless-claims extensions remain inactive unless their contracts, calendars, and sampling rules are verified in a pre-core amendment. They must not be added later to compensate for inconvenient CPI results.

\subsection{Optional account evidence}

The core study does not require a trade or a privately observed balance. An optional extension may use existing positions of consenting holders through read-only records. Keep the participant/account scope explicit and share only appropriately redacted derivatives.

Kalshi's balance documentation separates available balance and portfolio value and provides a general update time \cite{kalshi-balance}. Its settlement endpoint returns contract-related settlement records for direct member accounts \cite{kalshi-settlements}; it is not assumed to supply the record of an FCM's customer. Neither field definition alone proves the exact instant that a particular payout became usable for a specified next action.

Reconcile records within the same participant, account/subaccount, and exchange scope as the entitlement; do not pool records from different scopes. An account analysis must reconcile other fills, deposits, withdrawals, fees, collateral releases, netting, and simultaneous settlements, and applicability follows the exact action predicate and reconciled entitlement. A zero net balance movement does not show that availability never occurred, since offsets or earlier collateral release can hide it. No orders, cancellations, transfers, deposits, or withdrawals will be initiated for this study. If attributable availability cannot be established, the result remains unknown rather than being inferred from an aggregate update.

\subsection{Adjudication and publication of the second part}

Payoff predicate, source authority, vintage, and relevant content are bound before timestamps are interpreted. Where feasible, two assessors independently evaluate source and rule records with prices, outcomes, and lifecycle times hidden, and resolve disagreements in a retained adjudication record. The record identifies the assessors, any automated support, and the basis for each decision.

After the first post-effective release, a dated collection note can show the observed public schema, collection coverage, and one worked certificate. It should not be presented as the completed three-release study.

The planned Part II follows the fixed administrative cut-off and reports every enrolled case, including unavailable evidence, unresolved reviews, and protocol deviations. Its success criterion is a reconstructible account of what the evidence supports. Strong, weak, and mixed reconstruction are all valid results.

\section{Limitations and contribution boundary}

This paper makes a targeted primary-document audit, not an exhaustive interpretation of all legal duties affecting an exchange or intermediary. It does not determine venue compliance. The source cut-off is 30 November 2026; later amendments, guidance, schemas, rulebooks, and terms require a dated update.

The methodological ingredients are established. Endpoint separation, graded observation, snapshot bracketing, interval contrasts, and first/stable decidability come from earlier work; Appendix~\ref{sec:intro-overlap} makes that boundary explicit. The new object is the application-specific binding from a disclosed field and retained evidence to a defensible target range, accompanied by constructed examples and a prospective plan.

The temporal model treats finite conjunctions of rational difference constraints over finite endpoint variables. It does not cover arbitrary disjunctive temporal models or represent a nonoccurring endpoint as a finite variable. Authenticating publication histories, establishing source authority and clock bounds, and attributing account cash flows require separate evidence. Sharpness under the supplied constraints does not establish complete empirical identification without the extension condition of Proposition~\ref{prop:graph}(c).

The planned CPI series is deliberately small. It emphasizes inspectable evidence and protocol feasibility over broad external validity. Three source releases cannot establish a universal settlement latency or a venue-wide causal effect. Additional studies may expand the cohort after a separately documented design decision.

\section{Conclusion}

The meaningful unit of settlement analysis is a defined claim supported by evidence. The documentary result of Part I is that the settlement information added by \S\,16.03(b)(2) does not itself supply the source-publication, determination, and settlement-state timestamp records from which the fixed contrasts are formed, so the mandate alone does not guarantee that they can be evaluated directly. Additional disclosures can close some gaps; incomplete observation, ambiguous semantics, and unmeasured account transitions can leave others open.

Part I provides the field-to-target audit, the conditional identification argument, an exact temporal procedure with its assumptions, and verified constructed examples. It also states a proposed design whose adverse outcomes are reportable.

The reporting provisions central to this study take effect on 29 January 2027. The remaining question is empirical: \emph{after implementation, which records and justified bridges are actually available, and how much do they narrow the fixed targets?} Part II will put that question to the record that is made available, without assuming the answer.

\appendix
\Needspace{18\baselineskip}
\section{Relationship to earlier work}
\label{sec:intro-overlap}

\begin{longtable}{P{47mm}P{101mm}}
\caption{Relationship to earlier work and the contribution boundary.}
\label{tab:prior-work}\\
\toprule
Earlier contribution & What is inherited, and the boundary respected in this paper\\
\midrule
\endfirsthead
\toprule
Earlier contribution & What is inherited, and the boundary respected in this paper\\
\midrule
\endhead
\emph{Outcome Determination and Settlement Finality on Kalshi} \cite{nechepurenko-kalshi}
& Separates venue-level public finality from member cash, which it does not measure; grades the observation of individual finality coordinates, including first and last determination and finalization; places a state change seen only in two snapshots in the interval between them; argues that a terminal record does not identify the lifecycle path; and reports prospective path and coverage methods and determination-to-public-endpoint durations for a pre-rule population. Proposition~\ref{prop:bracket} extends the snapshot bracket to interval-valued as-of times; \(T_3\) is in the same family of contrasts.\\[4pt]
\emph{Two Models of Event Finality} \cite{nechepurenko-twomodels}
& Develops mechanism-aware comparison certificates, functional endpoint alignment, observation grades recorded separately from right censoring, release-level dependence units, and the contrast range of two interval-observed durations. Those foundations are inherited; the evidence certificate here is a single-venue record with a different purpose.\\[4pt]
\emph{Resolution Is Not Settlement, Part II} \cite{nechepurenko-ris2}
& Distinguishes protocol finality from observed holder redemption on Polymarket using two-history arguments, and separates administrative censoring from failure. Proposition~\ref{prop:nonid} applies the same argument to a public record and an account target. A venue-state timestamp is not introduced here as a sufficient account-cash measure.\\[4pt]
\emph{From Public Evidence to Contractual Outcome} \cite{nechepurenko-decidability}
& Distinguishes first and stable decidability, shows that a source name and timestamp do not identify decidability, and notes that interval evidence yields latency bounds rather than points. It also reports existing prospective collection infrastructure. The present paper uses those distinctions when binding source evidence and defines a separate cohort.\\[4pt]
\emph{Data Vintages and Evidence Granularity} \cite{nechepurenko-vintages}
& Already separates rule availability, predicate sufficiency, source admissibility, and temporal identification. A field's existence is not introduced here as sufficient evidence.\\[4pt]
\emph{Terminal Prices and Observation Staleness} \cite{nechepurenko-staleness}
& Already uses frozen sampling and distinguishes an old price from a current response. Our public-tape discussion supplies no new price-discovery estimate.\\[4pt]
Dechter, Meiri, and Pearl \cite{dechter1991}
& Temporal-constraint propagation and polynomial shortest-path reasoning are classical. The strict-constraint argument of Section~\ref{sec:procedure} extends that reasoning transparently and is not claimed as a new theorem.\\[4pt]
Lamport \cite{lamport1978}
& Partial causal order and physical-clock uncertainty are established foundations, not newly discovered properties of event markets.\\
\bottomrule
\end{longtable}

The contribution is the new rule's documentary field audit, explicit assumptions translating heterogeneous observations into temporal constraints, the treatment of shared clocks and strictness, and the fixed post-effective study design. The paper does not claim priority for the inherited methodological ingredients.

\section{A worked temporal certificate}

Consider the constructed target \(L=D-P\), measured in seconds from a common declared origin. Here \(P\) denotes publication of a specified source version and \(D\) denotes the specified exchange determination. Their meanings, common clock, and finite existence are stipulated for this example. Suppose
\[
P\in[100,104],\qquad D\in[130,136],
\]
and every pair in the rectangle \([100,104]\times[130,136]\) is admissible; there are no additional joint restrictions. The four weak constraints relative to \(x_0=0\) are
\[
\begin{aligned}
P-x_0&\le104, & x_0-P&\le-100,\\
D-x_0&\le136, & x_0-D&\le-130.
\end{aligned}
\]
The path from \(P\) through \(x_0\) to \(D\) has weight \(-100+136=36\); the reverse path has weight \(-130+104=-26\). Hence Proposition~\ref{prop:graph} gives
\[
26\le D-P\le36.
\]
The lower bound is attained at \((P,D)=(104,130)\), and the upper bound at \((100,136)\). Convexity of the admissible rectangle supplies every intermediate value, so the exact target range is the closed interval \([26,36]\).

The certificate records the stipulated endpoint meanings, clock and units, the closed interval evidence, the joint-feasibility premise, the four constraints, and the resulting bounded range. If the endpoint intervals were known but their Cartesian product were not jointly admissible, \([26,36]\) would remain a valid outer bound and need not be sharp. For real observations, each interval and semantic decision requires retained evidence and a justified temporal bridge; a source address or a timestamp's label alone does not supply that bridge.

\section*{Declarations}

\textbf{Use of artificial intelligence (AI).} Generative AI tools assisted with source discovery, manuscript drafting and revision, mathematical and editorial checks, and preparation of the internal numerical calculations. The author is responsible for the final content, interpretation, and any remaining errors.

\end{document}